\documentclass[10pt,twocolumn,aps,pre,superscriptaddress]{revtex4-2}

\usepackage{amsmath}
\usepackage{graphicx}
\usepackage{color}
\usepackage{upgreek}
\usepackage[linkcolor = blue, citecolor = blue, urlcolor = blue, colorlinks = true]{hyperref}
\usepackage[version=3]{mhchem}
\usepackage{commath,amssymb}
\usepackage{ushort}
\usepackage[dvipsnames]{xcolor}
\usepackage{tikz}
\usepackage{xfrac}
\usepackage{MnSymbol}
\usepackage{textcomp}

\begin{document}

\title{Phase Diagrams of Two-Dimensional Screened-Coulombic Two-Component Liquids}

\author{Eva Posp{\'i}\v{s}ilov{\'a}}
\affiliation{Institute of Materials and Machine Mechanics, D{\'u}bravsk{\'a} cesta 9, 845 13 Bratislava, The Slovak Republic}

\author{Logan H. Grant}
\affiliation{SUPA, School of Physics and Astronomy, Edinburgh University, EH9 3FD Edinburgh, The United Kingdom}

\author{Davide Marenduzzo}
\affiliation{SUPA, School of Physics and Astronomy, Edinburgh University, EH9 3FD Edinburgh, The United Kingdom}

\author{Tyler N. Shendruk}
\affiliation{SUPA, School of Physics and Astronomy, Edinburgh University, EH9 3FD Edinburgh, The United Kingdom}

\author{Joost de Graaf}
\email{j.degraaf@uu.nl}
\affiliation{Institute for Theoretical Physics, Utrecht University, Princetonplein 5, 3584 CC Utrecht, The Netherlands}

\date{\today}

\begin{abstract}
Modulated equilibrium phases, such as stripes and droplets, arising from competing short-range attractive and long-range repulsive interactions are common in two-dimensional soft-matter and biophysical systems. Combining Cahn-Hilliard theory for phase-separated systems with Debye-H{\"u}ckel electrostatics introduces a pair of length scales that stabilize microphases and can give rise to complex structures. Although both components of this combined theory are individually well understood, the morphology of the equilibrium phase diagram of the whole has not been systematically characterized. Here, we determine this diagram within a two-mode harmonic approximation. Over a wide parameter range, it possesses droplet and lamellae microphases, homogeneous and bulk phase-separated regions, as well as coexistences. The obtained phase behavior is reminiscent of modulated phases seen in dipole-dipole models of insoluble Langmuir monolayers, a connection that is made explicit here through a reparameterization. The quality of the two-mode approximation is assessed by considering higher-order modes and numerical calculations. Our equilibrium phase diagrams provide a foundation for studies of non-equilibrium dynamics in biological and soft-matter fluid-fluid systems with screened repulsive interactions.
\end{abstract}


\maketitle

\section{\label{intro}Introduction}

Systems with competing short-range attractive and long-range repulsive (SALR) interactions exhibit remarkable universality of their equilibrium phase diagrams in the concentration-temperature plane~\cite{archer2008, andelman1987, andelman-rev, patsahan2024, pekalski2014, ciach2016, andelman1995}. In two dimensions (2D), only three stable phases are reported~\cite{garel-doniach, pescia2010, yu2012, nagaosa2012, kim2015, mori2017, steil2025, dikshtein1983, andelman1987, pekalski2014, keller1998, mohwald1988, keller1999, faber1958, huebener1979, andelman-rev, archer2008, patsahan2021, patsahan2024, ivlev1998, imperio2004, parola2017}: a homogeneous phase (H), a lamellar phase (L), and a hexagonal droplet suspension (D). Upon increasing the relative concentration $\phi$ of one of the constituent species starting from the homogeneous phase, the sequence $H$ $\to$ $D$ $\to$ $L$ $\to$ $D$ $\to$ $H$ of phases is commonly observed. This result is obtained in systems as diverse as ferromagnetic thin films~\cite{garel-doniach, pescia2010, yu2012, nagaosa2012, kim2015, mori2017, steil2025, dikshtein1983}, Langmuir lipid monolayers~\cite{andelman1987, pekalski2014, keller1998, mohwald1988, keller1999}, type-I superconductors~\cite{faber1958, huebener1979, andelman-rev}, colloidal solutions~\cite{archer2008, patsahan2021, patsahan2024, ivlev1998, imperio2004, parola2017}, and diblock copolymers~\cite{castelletto2004, hamley1995, vassiliev2006, floudas2026, vigil2023}. Another sequence of phases that is typically observed is $H$ $\to$ $D$ $\to$ $L$ $\to$ $H$, when starting from the disordered homogeneous phase and decreasing the temperature $T$. The low-$T$ homogeneous phase represents the ordered system after the macroscopic decomposition into its components.

Recently, we numerically studied a two-dimensional phase-field model of a two-component liquid for which there is a screened repulsive electrostatic interaction between the constituents~\cite{grant2027}. We reported on hallmarks consistent with SALR diagrams~\cite{andelman1987, andelman-rev, ortix2018, ortix2008, patsahan2021, patsahan2024}, as well as complex irregular patterns. This numerical study reported the formation of labyrinthine shapes and amorphous droplet suspensions in 2D, close to the linear-stability curve, which may be stabilized by configurational entropy at finite temperature. However, the equilibrium phase diagram for this system, against which these results can be benchmarked, has not been described theoretically so far.

Here, we close this knowledge gap by computing the equilibrium phase diagram using the two-mode harmonic approximation. This approach has the advantage that it removes time, size, discretization, and initial-condition dependencies that may be present in direct simulations. However, it is constrained to the states composed of a limited set of wavenumbers. Although labyrinthine patterns cannot be well described by such an approach, phase diagrams obtained by the two-mode-approximation can provide insight as to where and why they may be found. We also make clear the connection to the SALR literature by explicitly comparing to the phase diagrams computed for Langmuir monolayers of polar molecules~\cite{andelman1987}, revealing the close relationship between our system and experimental and theoretical phase diagrams obtained for its SALR relatives.

The paper is organized as follows. Section~\ref{methods} introduces the model, the $N$-mode harmonic approximation for lamellar and hexagonal droplet phases, the common-tangent construction of phase diagrams, and numerical methods used for further verification. Section~\ref{results} presents the linear stability analysis, analytical phase boundaries, and equilibrium phase diagrams in the two-mode approximation. To provide validation and background for the analytical results in the two-mode approximation, they are compared with the phase diagrams familiar from literature and outcomes of the numerical simulations. The assessment is complemented with the demonstration of convergence with increasing number of harmonic modes. Finally, Section.~\ref{conclusions} summarizes the main findings and outlines future directions.

\section{\label{methods}Methods}

The introduction of the methods starts with the definition of the Cahn-Hilliard/Debye-H{\"u}ckel (CHDH) model under investigation in Section~\ref{chdh-def}. Next, Section~\ref{n-mode} describes the competing phases and provides the general $N$-mode harmonic approximation. Section~\ref{equi-constr} follows with details on the numerical optimization of parameters for the modulated phases and the construction of the equilibrium phase diagrams. Lastly, Section~\ref{numerics} specifies the finite-difference calculations with which the semi-analytic phase diagrams are contrasted.

\subsection{\label{chdh-def}The Cahn-Hilliard/Debye-H{\"u}ckel Model}

The analytical equilibrium phase diagram is constructed within the Ginzburg-Landau framework for the CHDH theory~\cite{grant2027}. The system under investigation is a two-fluid system, consisting of a charged and a neutral fluid. The electrostatic potential $\psi(\vec{r})$, induced by the charged fluid with the relative concentration $\phi(\vec{r})$ at point $\vec{r}$, is screened by the redistribution of counterions and coions within the neutral electrolyte, represented by the second fluid. The free-energy functional%
\begin{equation}
\mathcal{F}[\phi,\,\psi] = \int f(\phi,\,\psi)\,\mathrm{d}\vec{r}
\end{equation}
is determined by the free-energy density
\begin{align}
f &= \frac{a}{4}\,\phi^{2}(\phi - b)^{2} + \frac{\kappa}{2}(\nabla\phi)^{2} - \frac{\varepsilon}{2}(\nabla\psi)^{2} - \frac{\varepsilon}{2\lambda_{d}^{2}}\,\psi^{2} + c\phi\psi \, .
\label{fun-chdh}
\end{align}
The first term $a\phi^{2}(\phi - b)^{2}/4$ in Eq.~\eqref{fun-chdh} stands for the Cahn-Hilliard (CH) double-well potential with a pair of energy minima at $\phi_{1} = 0$, $\phi_{2} = b$ for $a > 0$. The second term $\kappa(\nabla\phi)^{2}/2$ incorporates the interfacial energy, proportional to the interface cost $\kappa > 0$. The next three terms give the screened Poisson contribution. Minimizing these three terms with respect to the $\psi$ field reproduces the Debye-H{\"u}ckel (DH) equation. In these terms, $\varepsilon$ stands for the spatially-independent dielectric permittivity of the electrolyte, and $\lambda_{d}$ designates the Debye screening length. The final term $c\phi\psi$ couples the potential $\psi$ to the relative concentration $\phi$ with $c$ representing the charge density of the charged fluid. The CHDH model is expected to exhibit features reminiscent of SALR colloids, because the double-well contribution effectively acts as a short-range attractive potential, whereas the screened Coulomb components represent a relatively long-range repulsion for sufficiently large $\lambda_{d}$~\cite{ortix2018, desai1995, tarzia2006, tarzia2007, archer2024}.

Throughout this work, time evolution of the CHDH system is governed by the continuity equation for the globally conserved concentration $\phi$, wherein the functional derivative $\delta F/\delta\phi = \mu$ plays the role of the chemical potential~\cite{tarzia2007, ch1958, bray1994}. The electrostatic field rapidly responds to changes in $\phi$ concentration instantaneously,~i.e., the $\psi$ field satisfies the free-energy minimization condition $\delta\mathcal{F}/\delta\psi = 0$. This assumption is expected to hold for charged colloids~\cite{istvan2022, deserno2002, trizac1997, denton2019}. After the dimensional reduction, the system is described by the two coupled equations
\begin{subequations}
\begin{align}
\frac{\partial\phi}{\partial t} &= \Delta\left[\phi^{3} - \frac{3}{2}\,\phi^{2} + \frac{1}{2}\,\phi - \Delta\phi + \psi\right] \, , \label{ch} \\
\Delta\psi &= a_{1}\psi - a_{2}\phi \, . \label{dh}
\end{align}
\end{subequations}
For notational convenience, the same symbols for the reduced (dimensionless) variables are used as for their dimensional counterparts in Eq.~\eqref{fun-chdh}. Two reduced parameters control the behavior of the theory. The first is
\begin{equation}
a_{1} = \frac{\ell^{2}}{\lambda_{d}^{2}} \, ,\label{q}
\end{equation}
which represents the squared ratio of the interface thickness $\ell = \sqrt{\kappa/(ab^{2})}$ and the Debye screening length $\lambda_{d}$. The second reads
\begin{equation}
a_{2} = \frac{c^{2}\kappa}{\varepsilon ab^{2}}\,\frac{1}{ab^{2}} \, ,\label{r}
\end{equation}
and compares typical energy scales of the CH ($\sim ab^{2}$) and DH ($\sim c^{2}\kappa/(\varepsilon ab^{2})$) contributions. Large $a_{2} \gg 1$ and small $a_{1} \ll 1$ values imply strong and unscreened repulsive electrostatic interactions, respectively, which is expected to result in homogeneous solutions. In the opposite limit of small $a_{2} \ll 1$ or large $a_{1} \gg 1$, charge separation is anticipated, since electrostatic interaction becomes negligible.

\subsection{\label{n-mode}\boldmath{$N$}-mode Approximation}

\begin{figure}[!htbp]
\centering
\includegraphics[width = \columnwidth]{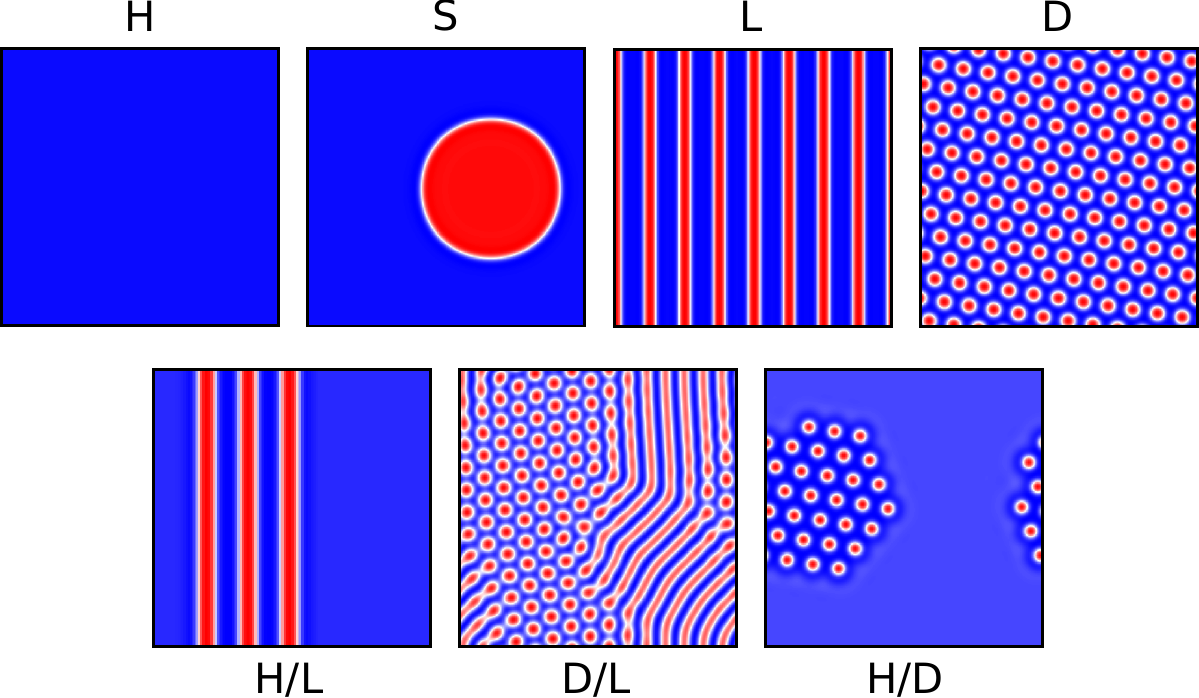}
\caption{\label{phases}Illustrations of the phases and their coexistence as accounted for within the two-mode harmonic approximation. \textbf{(top)}~Four pure phases: a homogeneous phase (H), a macroscopically charge-separated state (S), a lamellar phase (L), and a hexagonal droplet suspension (D). \textbf{(bottom)}~Coexistences: homogeneous/lamellar (H/L), droplet/lamellar (D/L), homogeneous/droplet (H/D). The color maps represent $\phi(x,y)$ with red indicating the presence of the charged liquid ($\phi \approx 1$), whereas the blue background stands for the surrounding neutral electrolyte ($\phi \approx 0$). The snapshots are obtained using finite-difference calculations (Section~\ref{numerics}).}
\end{figure}

Four phases are considered in the present analysis: first, the \textit{homogeneous} solution (H) with constant charge density $\phi_{0}$; second, the macroscopic \textit{charge-separated} phase (S), consisting of the two homogeneous liquids with constant charge densities $\phi_{1} < \phi_{0}$ and $\phi_{2} > \phi_{0}$; third, the \textit{lamellar} pattern (L); and fourth, the \textit{hexagonal droplet} pattern (D). The quartet of phases and coexistences are depicted in Fig.~\ref{phases}.

To explore these four phases and to predict a phase diagram for the CHDH system semi-analytically, a two-mode harmonic approximation is applied~\cite{2mode2012}. The approximation is used to model the spatially varying charge concentration $\phi(x,y)$ of the lamellar L and droplet D phases about the mean value $\phi_{0}$, accounting for harmonics at the fundamental wave number $k$ and its first overtone $2k$ with amplitudes $A$ and $B$, respectively. Higher-order harmonic approximations are also used in this work; thus, we introduce the general $N$-mode approximation here. The lamellar L phase is then represented as
\begin{subequations}
\begin{align}
\phi_{L}(\vec{r}) &\approx \phi_{0} + \sum_{n=1}^{N}A_{n}\cos(nkx) \, , \\
\psi_{L}(\vec{r}) &\approx \frac{a_{2}}{a_{1}}\,\phi_{0} + \sum_{n=1}^{N}A_{n}\,\frac{a_{2}}{a_{1} + (nk)^{2}}\,\cos(nkx) \, , \label{lam}
\end{align}
\end{subequations}
and the two-dimensional hexagonal-droplet phase D is given by
\begin{subequations}
\begin{align}
\phi_{D}(\vec{r}) &\approx \phi_{0} + \sum_{n=1}^{N}A_{n}\Biggl[\cos(nkx)\,\, + \Biggr. \notag\\
&\qquad\qquad + \Biggl.2\cos\left(\frac{nkx}{2}\right)\cos\left(\frac{\sqrt{3}}{2}\,nky\right)\Biggr] \, , \\
\psi_{D}(\vec{r}) &\approx \frac{a_{2}}{a_{1}}\,\phi_{0} + \sum_{n=1}^{N}A_{n}\Biggl[\frac{a_{2}}{a_{1} + (nk)^{2}}\,\cos(nkx)\,\, + \Biggr.\notag\\
&\quad\quad + \Biggl.\frac{2a_{2}}{a_{1} + (nk)^{2}}\,\cos\left(\frac{nkx}{2}\right)\cos\left(\frac{\sqrt{3}}{2}\,nky\right)\Biggr].
\label{drop}
\end{align}
\end{subequations}
The free-energy density 
\begin{equation}
f = f^{\mathrm{dw}} + f^{\mathrm{ifc}} + f^{\mathrm{ele}} 
\label{f}
\end{equation}
is composed of the three contributions: the double-well $f^{\mathrm{dw}}$, the interfacial $f^{\mathrm{ifc}}$ and the electrostatic $f^{\mathrm{ele}}$ terms.

Because they are eigenfunctions of the Laplacian, the screened Coulomb electrostatic contribution can be expressed as
\begin{subequations}
\begin{align}
f^{\mathrm{ele}}_{L} &\approx \frac{r}{2q}\,\phi_{0}^{2} + \frac{1}{4}\sum_{n=1}^{N}A_{n}^{2}\,\frac{a_{2}}{a_{1}+(nk)^{2}},\label{f_ele_L} \\
f^{\mathrm{ele}}_{D} &\approx \frac{r}{2q}\,\phi_{0}^{2} + \frac{3}{4}\sum_{n=1}^{N}A_{n}^{2}\,\frac{a_{2}}{a_{1}+(nk)^{2}} \, .
\label{f_ele_D}
\end{align}
\end{subequations}
Likewise, the interfacial free energy is expressed by
\begin{subequations}
\begin{align}
f^{\mathrm{ifc}}_{L} &\approx \frac{1}{4}\sum_{n=1}^{N}A_{n}^{2}(nk)^{2},\label{f_ifc_L} \\
f^{\mathrm{ifc}}_{D} &\approx \frac{3}{4}\sum_{n=1}^{N}A_{n}^{2}(nk)^{2} \, .
\label{f_ifc_D}
\end{align}
\end{subequations}
The double-well contribution, however, takes more involved form, containing various non-linear terms, which are challenging to generalize. It is therefore stated here exclusively in its two-mode approximation form, where the mapping $A_{1} = A$ and $A_{2} = B$ is applied 
\begin{subequations}
\begin{align}
f^{\mathrm{dw}}_{L} &\approx \frac{\phi_{0}^{2}}{4}\left(\phi_{0} - 1\right)^{2} - \frac{1}{4}\,\Gamma\left(A^{2} + B^{2}\right) + \notag\\
&\quad + \frac{3}{32}\left(A^{4} + B^{4}\right) + \frac{3A^{2}B^{2}}{8} + \notag \\
&\qquad + \frac{3A^{2}B(2\phi_{0} - 1)}{8},\label{f_dw_L} \\
f^{\mathrm{dw}}_{D} &\approx \frac{\phi_{0}^{2}}{4}\left(\phi_{0} - 1\right)^{2} - \frac{3}{4}\,\Gamma\left(A^{2} + B^{2}\right) + \notag\\
&\quad + \frac{45}{32}\left(A^{4} + B^{4}\right) + \frac{3}{4}\left(A^{3} + B^{3}\right)\left(2\phi_{0} - 1\right) + \notag \\
&\qquad + \frac{9}{2}\,A^{2}B^{2} + \frac{9}{8}\,A^{2}B(2\phi_{0} - 1) + \frac{9}{4}\,A^{3}B \, . \label{f_dw_D}
\end{align}
\end{subequations}
Here, $\Gamma = 1/4 - 3(\phi_{0} - 1/2)^{2}$ is a substitute for the mean concentration $\phi_{0}$ that will be useful in the linear stability analysis of Section~\ref{lsa}. The cubic $A^{3}$ and $B^{3}$ terms are a special feature of the hexagonal droplet phase, since it has a three-vector basis~\cite{andelman1987}. In Section~\ref{accuracy}, the two-mode approximation will be compared with the six-mode approximation in the $\phi_{0}$-$a_{2}$ plane for one particular choice of parameter $a_{1}$.

\subsection{\label{equi-constr}Constructing the Equilibrium Phase Diagram}

The non-linearity of the free-energy density in terms of the amplitudes $A$ and $B$, as well as its optimization with respect to the wave-number magnitude $k$, limits the analytic progress in deriving expressions for the binodals. The free-energy density is therefore minimized numerically using \texttt{SciPy} routines. For the two patterned phases $D$ and $L$, the amplitudes $A$ and $B$ of the two modes, together with the wave-number magnitude $k$, are free parameters. For $a_{1}$ values spanning the range $a_{1} \in (0,0.25)$ in steps of $0.01$, the free-energy density as a function of $\phi_{0}$ and $a_{2}$ is minimized on a grid of $500 \times 500$ points over the domain $\phi_{0} \in [0,1]$ and variable $a_{2}$ intervals covering the whole modulated-phase region, which depends on the value of $a_{1}$. Energy-minimizing $A$, $B$, and $k$ parameters are found numerically using the quasi-Newton Broyden-Fletcher-Goldfarb-Shanno (L-BFGS-B) approach for the droplet $D$ and lamellar $L$ modulated phases. Stochastic differential evolution is performed once for both $D$ and $L$ phases in every phase-space point to improve convergence. The numerically faster BFGS method is run from twenty six distinct initial conditions, including the output of the numerical optimization at the preceding grid point of the rectangular numerical lattice. The lattice is traversed row by row along the $a_{2}$ direction. The resulting free-energy density is made convex as a function of $\phi_{0}$, which is equivalent to performing a common-tangent construction~\cite{chull2012}. Two-phase coexistence regions are identified as the regions where the common tangent does not coincide with any of the pure phases. The obtained coexistence regions, denoted by ``$X/Y$'' where $X$ and $Y \in \{H, S, L, D\}$, are subsequently transferred to the $a_{1}$-$a_{2}$ plane for the chosen $\phi_{0}$ slices, some of which are portrayed in Section~\ref{a1-a2}.

\subsection{\label{numerics}Numerical Simulations}

To complement the mode analysis, the coupled system of Eqs.~\eqref{ch} and \eqref{dh} is solved numerically on a Cartesian square lattice with $150 \times 150$ grid points and periodic boundary conditions. A central-difference discretization (grid spacing $\Delta x = 2.0$; box size $V = 300 \times 300$) and Euler-forward iteration scheme (time step $\Delta t = 0.1$) are employed. These spatial and temporal steps are found to be adequate, as we will return to shortly. Homogeneous states, perturbed using uniform noise with amplitude from the interval $0.01 - 1.0$, serve as the initial configurations. A total simulation time of $1 \times 10^{7}$ is employed to obtain stabilized patterns. This approach allows to assess the reliability of the two-mode analytical phase diagram obtained in Section~\ref{phi0-a2}. At several points where numerical and analytical results are not found to be in agreement, the numerical phase-stability predictions are checked with $\Delta x = 1.0$ and $\Delta t = 0.01$, as well as with $\Delta x = 0.5$ and $\Delta t = 0.001$, starting from the two-mode results in the respective periodic cells.

\section{\label{results}Results}

This section is subdivided into seven parts. Section~\ref{lsa} derives a boundary for the linearly stable homogeneous solution, the LSA curve. Next, Section~\ref{S-H} obtains an analytic expression for the line dividing the homogeneous phase and region of the macroscopic phase separation. Section~\ref{phi0-a2} constructs phase diagrams in the $\phi_{0}$-$a_{2}$ plane within the two-mode harmonic approximation. The convergence of the $\phi_{0}$-$a_{2}$ diagrams with increasing number of harmonic modes, $N \leq 6$, is demonstrated in Section~\ref{accuracy}. Section~\ref{comparison} reveals a remarkable topological agreement with the 3D Langmuir monolayer phase diagram~\cite{andelman1987}, also linking $a_{2}$ to temperature and experimental observations. In Section~\ref{a1-a2}, the $\phi_{0}$-$a_{2}$ phase diagrams are used to construct a projection onto the $a_{1}$-$a_{2}$ plane. Finally, Section~\ref{num} compares the two-mode approximation with numerical results for the CHDH model.

\subsection{\label{lsa}Linear Stability Analysis}

Linear stability analysis (LSA) tests the stability of the homogeneous solution $\phi(\vec{r}) = \phi_{0}$ everywhere in space with respect to an infinitesimally small perturbation $\delta\phi = \xi\mathrm{e}^{i\vec{k}\cdot\vec{r}}\mathrm{e}^{\sigma t}$ around its mean value $\phi_{0}$. For the CHDH model the dispersion relation reads
\begin{equation}
\sigma(k) = -k^{2}\left[-\Gamma + \left(k^{2} + \frac{a_{2}}{a_{1} + k^{2}}\right)\right],
\label{sigma}
\end{equation}
where $\Gamma$ is as introduced in Section~\ref{n-mode} and $k$ is the wave number. The maximal value of $\Gamma$, $\Gamma_{\mathrm{max}} = 1/4$, is attained on the symmetry axis, where $\phi_{0} = 1/2$, while its minimal value, $\Gamma_{\mathrm{min}} = -1/2$, occurs for $\phi_{0} \in \{0,1\}$. The dispersion relation implies that the homogeneous solution is linearly stable against infinitesimal perturbations above
\begin{equation}
a_2 =
\begin{cases}
    \left(\dfrac{a_1+\Gamma}{2}\right)^2
    & \text{for } a_1\leq\Gamma,\\
    \Gamma a_1
    & \text{for } a_1>\Gamma.
\end{cases}
\label{mixing}
\end{equation}
in the $a_{1}$-$a_{2}$ plane. This LSA line is plotted for comparison with the results of the two-mode (or higher-mode) harmonic approximation in Sections~\ref{phi0-a2}-\ref{a1-a2}. In the neighborhood close to the apex of the LSA curve, which is located at $\phi_{0} = 1/2$ with $\Gamma = 1/4$, the LSA curve is expected to follow the boundary between the homogeneous and modulated phases, as will be seen in Section~\ref{phi0-a2}. The modulated phases are only encountered for $a_{1} < 1/4$, where there exists a gap between the LSA curve and the homogeneous/bulk-separated (H/S) phase boundary in the $\phi_{0}$-$a_{2}$ plane.

Along the LSA curve, the magnitude of the characteristic wave vector, representing the fastest-growing harmonic mode, against which the homogeneous solution is unstable, reads
\begin{equation}
k_{\mathrm{e}}^{2} = \sqrt{a_{2}} - a_{1} \,,
\label{ke}
\end{equation}
determining the typical length scale of the modulated patterns. It follows that the typical size of the motifs depends on the values of both parameters $a_{1}$, $a_{2}$.

\begin{figure*}[tb]
\centering
\includegraphics[width = 0.67\textwidth]{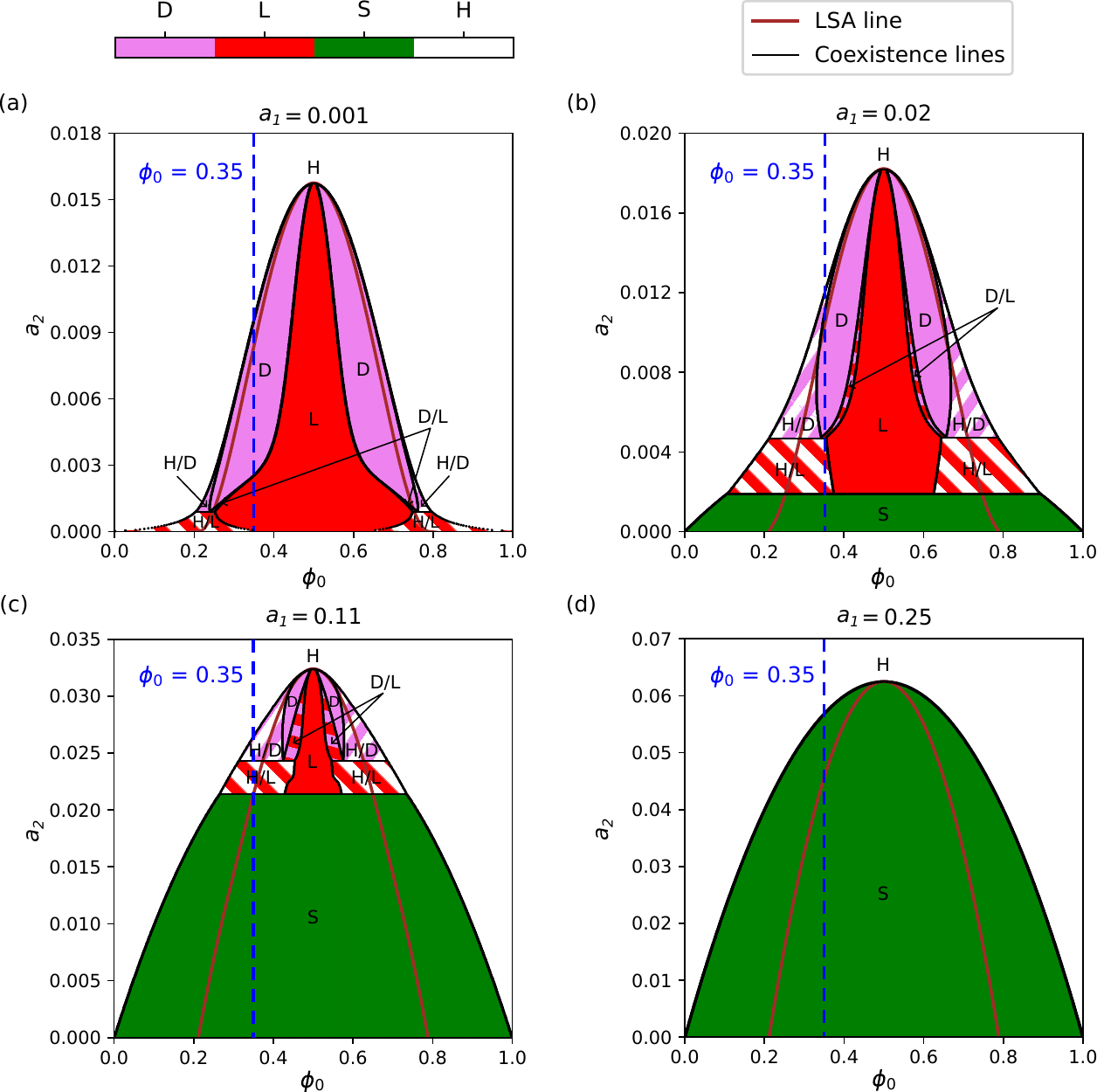}
\caption{\label{phi0-r}Equilibrium phase diagrams in the $\phi_{0}$-$a_{2}$ plane. Panels show the phase diagrams for $a_{1} \in \{0.001, 0.02, 0.11, 0.25\}$, as labeled. The solid brown curve shows the boundary that follows from the linear stability analysis (LSA), while the solid black curves provide binodals for coexistence. The color map indicates the phases belonging to the convex hull of the free-energy landscape. Coexisting phases are shown using a hashing of the two contributing shades. The coloring and labeling is as follows: homogeneous (white, H), charge-separated (green, S), microphase droplets (magenta, D), and microphase lamella (red, L). The blue dashed vertical line indicates the cut plane for the $a_{1}$-$a_{2}$ phase diagram construction in Section~\ref{a1-a2}.}
\end{figure*}

\subsection{\label{S-H}The Boundary between the Homogeneous Phase and Macroscopic Phase Separation}

To delimit the boundary between the homogeneous and macroscopically separated phases H and S, their free-energy densities are compared. Substitution of the constant homogeneous solution $\phi_{0}$ into Eq.~\eqref{fun-chdh}, gives the free-energy density of the homogeneous phase
\begin{equation}
\frac{\mathcal{F}_{\mathrm{H}}(\phi_{0})}{V} = \frac{\phi_{0}^{2}}{4}\left(\phi_{0} - 1\right)^{2} + \frac{a_{2}}{2a_{1}}\,\phi_{0}^{2} \,.\label{F_H}
\end{equation}
This curve has two wells and is concave in between, which results in the coexistence of the charged and neutral liquid as a bulk-separated phase. The respective binodals, delimiting the region where the phase separation of the homogeneous phase occurs, are given by
\begin{equation}
\phi_{\mathrm{B}\pm} = \frac{1}{2}\left(1 \pm \sqrt{1 - \frac{4a_{2}}{a_{1}}}\right).\label{binodals}
\end{equation}
The free-energy density of the bulk-separated phase S reads
\begin{equation}
\frac{\mathcal{F}_{\mathrm{S}}(\phi_{0})}{V} = \frac{a_{2}}{2a_{1}}\left(\phi_{0} - \frac{a_{2}}{2a_{1}}\right).\label{F_S}
\end{equation}
From Eqs.~\eqref{F_H} and~\eqref{F_S}, it then follows that the homogeneous solution H coexists with the charge-separated phase S along the curve
\begin{equation}
a_{2} = \phi_{0}(1 - \phi_{0})a_{1} \,.
\label{SH}
\end{equation}
This parabola in the $\phi_{0}$-$a_{2}$ plane and straight line in the $a_{1}$-$a_{2}$ plane, separating the S and H regions in Figs.~\ref{phi0-r}, \ref{nmode}, \ref{comp-andelman}, and \ref{q-r}, is an exact analytical result for the CHDH model. Along this line, the free-energy density of the homogeneous phase $\mathcal{F}_{\mathrm{H}}/V$ equals the macroscopically separated phase $\mathcal{F}_{\mathrm{S}}/V$. Thus, this line represents the points where both free-energy curves as a function of the ratio $a_{2}/a_{1}$ touch. At all other values of the ratio $a_{2}/a_{1}$ the inequality $\mathcal{F}_{\mathrm{S}} < \mathcal{F}_{\mathrm{H}}$ holds. Eq.~\eqref{SH} is equivalent to Eq.~\eqref{binodals} after the substitution $\phi_{\mathrm{B}\pm} \mapsto \phi_{0}$.

Now that the area of the macroscopic phase separation is delineated, we can understand more about the underlying mechanism for the CHDH system. The phase separation of the homogeneous field $\phi_{0}$ proceeds either spontaneously via spinodal decomposition or by nucleation. The latter option requires finite-size condensation centers. Between the inflection points of the homogeneous free-energy density curve
\begin{equation}
\phi_{\mathrm{S}\pm} = \frac{1}{2}\pm\sqrt{\frac{1}{3}\left(\frac{1}{4} - \frac{a_{2}}{a_{1}}\right)},\label{spinodals}
\end{equation}
continuous changes are energetically favourable and spinodal decomposition arises. In the remaining region between the binodal and spinodal points, the decomposition is mediated by nucleation events.

\subsection{\label{phi0-a2}\boldmath{$\phi_{0}$}-\boldmath{$a_{2}$} Phase Diagrams}

We start by analyzing the $\phi_{0}$-$a_{2}$ projections of the CHDH equilibrium phase diagram. The concentration $\phi_{0}$ on the horizontal axis is required for the construction of the convex hull and the identification of the coexistence regions. In Section~\ref{comparison}, we shall return to these phase diagrams and contrast them with phase diagrams of various SALR systems in the $\phi_{0}$-$T$ plane, after the appropriate rescaling of parameter $a_{2}$.

The diagrams with $a_{1} < 1/4$ (Fig.~\ref{phi0-r}a-c) are topologically identical and have the following generic features. The critical point, above which only the homogeneous phase is found, occurs at $\phi_{0} = 1/2$, $a_{2} = [(a_{1} + 1/4)/2]^{2}$, according to Eq.~\eqref{mixing} with $\Gamma = 1/4$. For greater values of $a_{2}$, electrostatic repulsion dominates over Cahn-Hilliard phase separation, thus stabilizing the homogeneous H phase, which can be interpreted as the high-temperature disordered state (Section~\ref{comparison}).

Below this critical point for $a_{1} < 1/4$, the modulated phases appear (Fig.~\ref{phi0-r}a-c). The central part around the symmetry axis $\phi_{0} = 1/2$ is occupied by the lamellar phase, in agreement with the literature on SALR equilibrium phase diagrams. This is because the L phase is invariant under the interchange of the charged and neutral liquid. The L phase is surrounded by the H phase. The convex-hull construction implies finite coexistence regions between both the H and D (H/D), as well as D and L (D/L) phases in the screened systems with $a_{1} > 0$.

Close to the apex of the LSA curve, the phase diagrams exhibit features reminiscent of a conserved 2D Swift-Hohenberg (SH) model~\cite{knobloch2013}. The most notable difference is that the inner H/D coexistence line intersects the LSA curve in the CHDH model, but does not in the SH model. The H/D region thus approaches the apex of the LSA curve from the outside of the region delimited by the LSA. We have verified this behaviour in the three- to six-mode harmonic approximations (Section~\ref{accuracy}). Intersections of the coexistence lines with the LSA curve are, however, not unique to the CHDH model, and have been observed in 2D colloid models~\cite{archer2008} and Langmuir lipid monolayer models~\cite{andelman1987}. Intersections are possible, because LSA does not guarantee stability of the H phase with respect to any perturbations, only with respect to the infinitesimal ones.

For sufficiently low values of parameter $a_{2}$ for the screened system, a region of the S phase appears (Fig.~\ref{phi0-r}a-c, green region), surrounded by the H phase. The modulated phases lose stability because electrostatic interactions become negligible compared to the Cahn-Hilliard contribution to the free energy in the limit $a_{2} \ll 1$. Alternatively, the S phase can be regarded as the low-temperature ordered coexistence of isotropic phases (Section~\ref{comparison}). However, the S phase differs from the bulk phase separation as found in the Cahn-Hilliard model. The liquid with the concentration $\phi_{2} > \phi_{0}$ carries the net electric charge density $c$, increasing the free-energy density of the system through the repulsive electrostatic part. It should also be noted that the S region is not present in the unscreened limit of $a_{1} \to 0$ ($\lambda_{\mathrm{d}} \gg L$), as captured in Fig.~\ref{phi0-r}a, in agreement with the literature on unscreened systems~\cite{ortix2018}.

On the other hand, when $a_{1} \geq 1/4$ (Fig.~\ref{phi0-r} d), the diagram comprises only the charge-separated phase (S, green region) surrounded by the homogeneous phase (H, white region). The situation describes the extreme case of strong screening (small Debye screening length), above which only H and S phases are stable. The modulated phases form in the region of the $\phi_{0}$-$a_{2}$ plane between the LSA curve and the parabola given by Eq.~\eqref{SH}. The latter represents the borderline between the H and S phases. This gap is zero for $a_{1} \geq 1/4$, for which the two curves touch in their common maximum. By comparison with the related SALR models, it is expected that the LSA curve separates the modulated phases from the H phase in the vicinity of the apex of the LSA curve. But for $a_{1} \geq 1/4$ the whole LSA curve lies inside the macroscopically separated region S. This rules out any modulated phases that would be both (i) delimited by the LSA curve and (ii) surrounded by the H phase.

\subsection{\label{accuracy}Accuracy of the Two-Mode Approximation}

\begin{figure}[h!]
\centering
\includegraphics[width = \columnwidth]{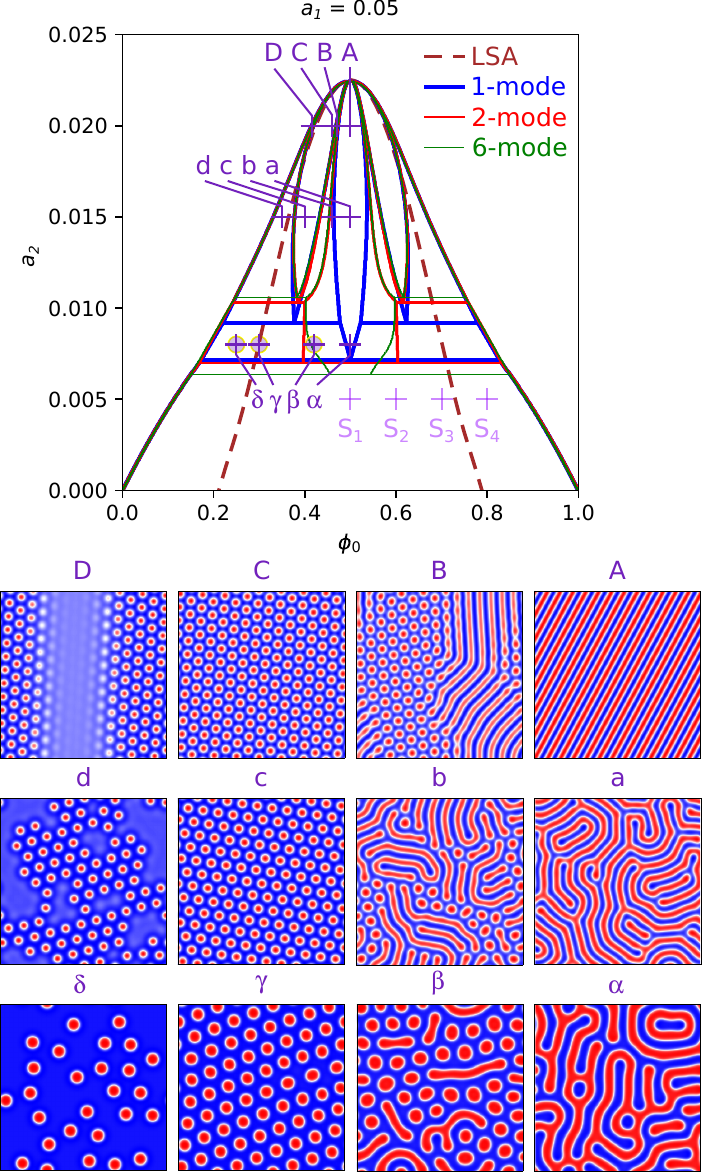}
\caption{\label{nmode}Quality of the two-mode approximation. \textbf{(top)}~Convergence of the $N$-mode harmonic approximation with increasing number of modes, $N \in \{1,\,2,\,6\}$, illustrated on the example of the $\phi_{0}$-$a_{2}$ equilibrium phase diagram for $a_{1} = 0.05$, complemented with the LSA curve. The violet pluses and letters indicate points where the system was studied numerically. \textbf{(bottom)}~States corresponding to the labeled points in the diagram. The color maps show $\phi(x,y)$ plots obtained by numerical evolution of the homogeneous initial condition with noise (red $\phi \approx 1$ and blue $\phi \approx 0$). Points in the diagram where the numerical results contradict the analytical expectation are marked with violet circles. From left to right, the four columns of the color maps belong to the $H/D$, $D$, $D/L$, and $L$ phases, respectively.  The borderline delimiting the stable homogeneous phase is confirmed numerically, at points $S_{1}$-$S_{4}$ the macroscopic phase separation takes place; these color maps are not displayed but are similar in structure to the ones shown in Fig.~\ref{phases}.}
\end{figure}

Having presented the results of the two-mode approximation in Fig.~\ref{phi0-r}, we now assess the convergence of the two-mode harmonic approximation by considering the $\phi_{0}$-$a_{2}$ phase diagram for $a_{1} = 0.05$.  For this representative value of $a_{1}$, all regions of the phase diagram --- including the phase coexistence --- cover approximately the same area, which helps to highlight the differences. Fig.~\ref{nmode} demonstrates the effect of increasing the number of modes $N$ from $N = 1$ to $6$. The Landau theory of phase transitions as well as the two-mode harmonic approximation are expected to be accurate near the apex of the LSA curve~\cite{andelman1987, knobloch2013}. This region indeed already is well-captured in the 1-mode approximation, with subsequent refinement leading to minimal changes.

Far below the apex of the LSA curve, {\it i.e.} in the H/L coexistence region of $0.012\gtrsim a_2 \gtrsim 0.006$ in Fig.~\ref{nmode}, the results of the two-mode harmonic approximation should be viewed in general as qualitative. The precise shape of the H/L coexistence region is sensitive to the number of modes used to describe it. For example, the bottom-most part of the H/L coexistence region does not yet converge even for $N = 6$ (Fig.~\ref{nmode}). The boundary between S at the bottom of the phase diagram and H/L is shifted downwards by $\Delta a_{2} \approx 5\times10^{-4}$ between two- and six-mode approximation. For comparison, the mode-refinement-induced shift of the boundary between H/L and H/D phases in upward direction is two-times smaller on the same $\phi_{0}$ interval. Additionally, for $\phi_{0} \in (0.4,\,0.5)$ the boundary of the H/L coexistence region from the L region at the centre of the phase diagram continues to evolve around the six-mode approximation, with an alternating cusp and plateau of the bottommost L region for odd and even $N$, respectively. The reason for the lack of convergence is that the system approaches the sharp-interface regime, where a large number of modes are necessary to accurately capture the shape of the interface. The macroscopically charge-separated isotropic state S appears in this limit, which is familiar from the Cahn-Hilliard theory~\cite{ch1958, liu1989, ham2022, anderson2017}. To obtain more quantitative results either higher harmonics or alternative semi-analytic approaches are needed. Overall, despite the general delicate convergence of the H/L region of the $\phi_{0}$-$a_{2}$ diagrams, the rest of the equilibrium phase diagram is well-converged in the two-mode approximation.

\subsection{\label{comparison}Comparison to Related Models}

\begin{figure*}[tb]
\centering
\includegraphics[width = 0.67\textwidth]{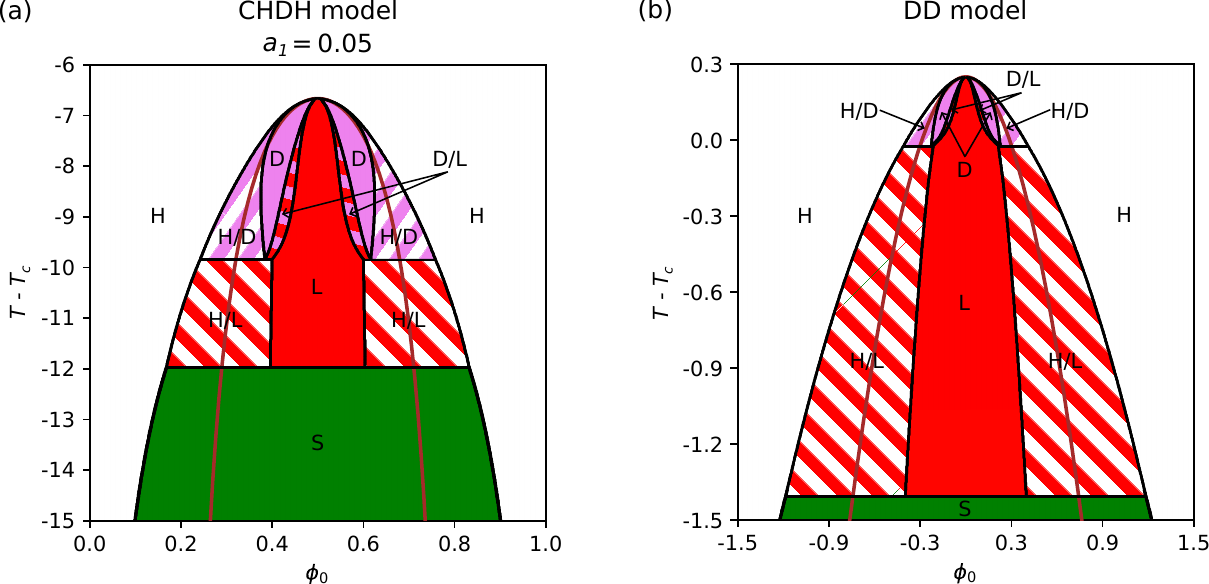}
\caption{Comparison of the equilibrium phase diagram in the $\phi_{0}$-$T$ plane of the present CHDH model for $a_{1} = 0.05$, panel \textbf{(a)}, with the equilibrium phase diagram of the two-parameter dipole-dipole (DD) model~\cite{andelman1987}, panel \textbf{(b)}. Both panels (a) and (b) are constructed in the two-mode harmonic approximation. The quantity on the ordinate axis is equal to $-1/\sqrt{a_{2}}$ in panel (a), whereas in panel (b) it is the dimensionless parameter $A$, Eq.~\eqref{a2-dd}; both quantities are directly proportional to the difference $T - T_{\mathrm{c}}$. The coloring is the same as in Fig.~\ref{phi0-r}.}
\label{comp-andelman}
\end{figure*}

In this system and more generally, modulated phases arise from a competition between a short-range attraction, favouring macroscopic phase separation, and a long-range repulsion, opposing coarsening. Their characteristic wavenumber $k^{\ast}$ is selected by the finite-$k$ minimum of the interaction kernel in Fourier space, known as the fluctuation spectrum $\hat{G}(k)$. The $k^{\ast}$ is determined by the balance between the interfacial and repulsive contributions $f^{\mathrm{ifc}}$ and $f^{\mathrm{ele}}$ (Eqs.~\eqref{f_ifc_L} and~\eqref{f_ele_L}, respectively) in the CHDH model. The attractive double-well potential is responsible for the phase segregation, but does not itself decide the preferred wavenumber at the harmonic level.

Related fluctuation spectra have been studied in various models~\cite{coto2019, andelman-rev, andelman1987, garel-doniach, ortix2018, knobloch2013}, often with temperature $T$ as a control parameter. To make the connection between the CHDH phase diagrams and these works, as well as to bridge to experiments, the parameter $a_{2}$ is mapped onto temperature. This is done through the linear proportionality near the critical point (with critical temperature $T_{c}$)
\begin{equation}
T - T_{\mathrm{c}} \propto - \frac{1}{\sqrt{a_{2}}} \propto -b^{2},
\label{temperature}
\end{equation}
where $b^{2}$ is the coefficient associated with the double-well potential. The resulting phase diagram is shown in Fig.~\ref{comp-andelman}a and remains topologically unchanged from Fig.~\ref{nmode} with the expected characteristic phase sequences preserved upon the rescaling.

Remarkably, different interaction kernels can produce topologically equivalent equilibrium phase diagrams. In the unscreened limit $a_{1} \to 0$, the CHDH model becomes a 2D Coulomb model, which shares its phase-diagram topology with the two-dimensional Swift-Hohenberg (SH) model~\cite{ortix2018, knobloch2013}. This can be understood from the behavior of their fluctuation spectra near the preferred wavenumber, where a quartic expansion provides a common description~\cite{coto2019, christensen1998, augustin2022}. In contrast, the one-dimensional SH model exhibits two critical points and second-order transitions~\cite{knobloch2013} and cannot be mapped onto the CHDH results.

Even more striking is the connection between the 2D CHDH model and systems with 3D dipole-dipole repulsion, such as Langmuir monolayers and thin ferromagnetic garnet films~\cite{garel-doniach}. The dipole-dipole models of insoluble Langmuir monolayers follow free-energy density~\cite{andelman1987}
\begin{equation}
f(\phi) = \frac{\phi^{2}}{2}\left(\frac{\phi^{2}}{2} + \alpha\right) + \frac{\kappa}{2}(\nabla\phi)^{2} + \phi(\vec{r})\,\frac{\mu^{2}}{2\pi}\int\frac{\phi(\vec{r}^{\prime})\,\mathrm{d}\vec{r}^{\prime}}{|\vec{r} - \vec{r}^{\prime}|^{3}} \, ,
\label{fun-dd}
\end{equation}
where $\alpha \propto T - T_{\mathrm{c}}$ stands for temperature. The first two terms are equivalent to the Cahn-Hilliard contribution to Eq.~\eqref{fun-chdh}. The last term amounts to the long-range repulsion between electric dipoles of a Langmuir monolayer~\cite{andelman1987}. The associated electrostatic field $\psi(\vec{r})$ generated by the $\phi(\vec{r})$ field is expressed by the integral over $\vec{r}^{\prime}$. The continuity equation for the globally conserved charge concentration $\phi$ can be found after the dimensional reduction, which produces single dimensionless parameter
\begin{equation}
A = \frac{\alpha\kappa}{\mu^{4}} \, , \label{a2-dd}
\end{equation}
representing the temperature difference $T - T_{\mathrm{c}}$ rescaled by the electrostatic dipole-dipole interaction energy across the interface. The two-mode approximation and linear stability analysis for the dipole-dipole model is detailed in Section~\ref{nmode-app}, for which the equilibrium phase diagram is shown in Fig.~\ref{comp-andelman}b~\cite{andelman1987, garel-doniach}.

The topological equivalence of the the CHDH system (Fig.~\ref{comp-andelman}a) and dipole-dipole model (Fig.~\ref{comp-andelman}b) is striking. Both systems exhibit the charge separated phase at the lowest temperatures and a lamellar microphase at higher temperatures centered on $\phi_0=1/2$ with droplet phases on either side. Both phase diagrams exhibit the same coexistence regions, though their relative sizes and locations shift. The CHDH phase diagram can be smoothly stretched into the dipole-dipole model and the only apparent difference is the proportion of the phase regions relative to each other.

Despite sharing a double-well attractive potential, the repulsive kernels differ substantially between the two models in Fig.~\ref{comp-andelman}: $G(R) \propto  1/R^{3}$ for dipolar interactions, compared with $G(R) \propto -\log(\sqrt{q}R)$ at short distances and $G(R) \propto \exp(-\sqrt{q}R)/\sqrt{R}$ at large distances for screened 2D Coulomb interaction. The observed topological equivalence suggests that equilibrium phase diagrams may be remarkably insensitive to the precise form of the repulsive interaction in some cases. Extending this insight to other kernels, including screened 3D Coulomb and general $1/R^{n}$ interactions with $n\leq 4$~\cite{barci2013}, as well as 3D systems, could establish a useful classification of equilibrium phase diagrams and facilitate their experimental interpretation.

\subsection{\label{a1-a2}\boldmath{$a_{1}$}-\boldmath{$a_{2}$} Phase Diagrams}

\begin{figure*}[tbp]
\centering
\includegraphics[width = 1.0\textwidth]{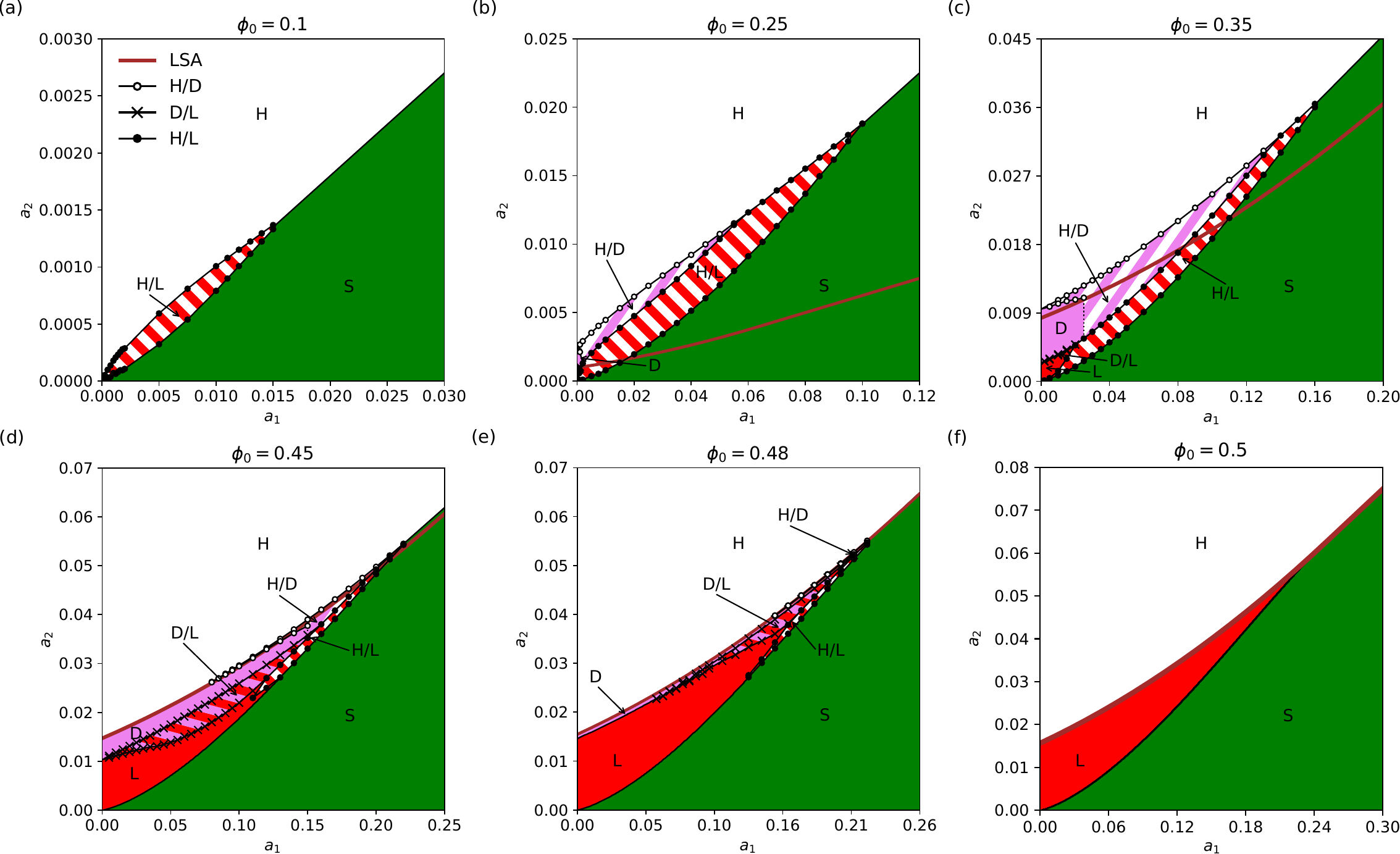}
\caption{\label{q-r}Evolution of the analytical equilibrium phase diagram in the $a_{1}$-$a_{2}$ plane upon increasing the mean concentration $\phi_{0}$. The use of coloring is the same as that in Fig.~\ref{phi0-r} . The solid and open dots, as well as crosses, indicate the $a_{1}$-slice values from which the diagram is constructed. Note that for $\phi_{0} < 1/2 - \sqrt{1/12} \approx 0.2113$, $\Gamma$ is negative and consequently all $a_{1} > 0 > \Gamma$. Equation~\eqref{mixing} further implies that $a_{2} < 0$ along the whole LSA curve, which is unphysical according to its definition in Eq.~\eqref{r}. Thus in panel (a) the LSA line is not shown.}
\end{figure*}

To construct $a_{1}$-$a_{2}$ phase diagrams fixed-$\phi_{0}$ section lines are drawn over the $\phi_{0}$-$a_{2}$ diagrams in Fig.~\ref{phi0-r} , which are used to construct the $a_{1}$-$a_{2}$ diagrams in Fig.~\ref{q-r}. We do this for multiple mean concentrations to explore how the phase behavior changes with increasing $\phi_{0}$. Color maps displayed in Fig.~\ref{q-r} represent phases in thermodynamic equilibrium, as predicted by the two-mode harmonic approximation. Since the diagrams are invariant under the transformation $\phi_{0} \mapsto 1 - \phi_{0}$, the panels of Fig.~\ref{q-r} have been constrained to the region $\phi_{0} \leq 1/2$.

For the lowest values of $\phi_{0}$ close to zero in Fig.~\ref{q-r}a, the outermost H/L coexistence region starts to emerge. For even smaller values of $\phi_{0}$, this coexistence region shrinks to smaller and smaller area. For $\phi_{0} \gtrsim 0.22$, an H/D region bordering on the H/L from above becomes apparent (Fig.~\ref{q-r}b). Around $\phi_{0} \approx 0.3$, pure L and D phases with their common D/L coexistence area begin to arise  in the region of lowest $a_{1}$ and $a_{2}$ (Fig.~\ref{q-r}c). The two pure phases progressively squeeze the H/L and H/D coexistence regions out of the phase diagram, which become negligible at around $\phi_{0} \approx 0.45$ (Fig.~\ref{q-r}d-e). Finally, on the axis of symmetry, where $\phi_{0} = 0.5$ (Fig.~\ref{q-r}f), there is only the lamellar modulated phase between the bulk homogeneous H and charge-separated S phases.

\subsection{\label{num}Comparison with Numerical Results}

To verify the analytical phase diagrams constructed in the $N$-mode harmonic approximation, the system is evolved numerically starting from several homogeneous initial conditions with varying noise (Section~\ref{numerics}). The resulting $\phi(x,y)$ patterns are plotted in Fig.~\ref{nmode} for several state points. The location of state points is indicated using pluses and lettering in the top diagram.

In the close vicinity of the apex of the $\phi_{0}$-$a_{2}$ phase diagrams, numerical results agree with the prediction of the two-mode and even with the one-mode harmonic approximation (points A-D in Fig.~\ref{nmode}). With decreasing $a_{2}$, the same sequence of phases $H$ $\to$ $H/D$ $\to$ $D$ $\to$ $D/L$ $\to$ $L$ is observed when the relative mean concentration of the charged fluid $\phi_{0}$ is increased from zero to the axis of symmetry of the diagram. This holds even for the lowest values of $a_{2}$ considered numerically (points $\alpha$-$\delta$ in Fig.~\ref{nmode}). Below this value of $a_{2}$, the macroscopic phase separation takes place, represented by the bottommost S phase, corroborated by the points $S_{1}$-$S_{4}$. The borderline dividing the homogeneous solution from microscopically and macroscopically separated phases has been also confirmed numerically across the whole $\phi_{0}$-$a_{2}$ plane for $a_{1} = 0.05$. In addition, the stabilization of inhomogeneities which have inside smaller inhomogeneities can be seen, for example, stripes of droplets alternating with stripes of stripes (panel B in Fig.~\ref{nmode}), in agreement with previous reports~\cite{ortix2018, ortix2008}.

Upon decreasing $a_{2}$, the convergence of patterns towards thermodynamically stable phases is hindered by the low effective temperature (see Eq.~\eqref{temperature}). This leads to the labyrinthine patterns on the axis of symmetry (panels a and $\alpha$ in Fig.~\ref{nmode}), while panel A still exhibits a regular lamellar pattern. Irregular droplets can also be witnessed in panel $\delta$, while regular hexagonal patterns are seen in panels D and d. In addition, disorder is evident in panels b, $\beta$, and $\gamma$, when contrasted with their regular counterparts in panels B and C, respectively. The numerically obtained disordered configurations appear to be arrested metastable states.

The H/L coexistence region, a consequence of the tapering off the hexagonal droplet suspension with the decreasing value of $a_{2}$, which was predicted in the two- to six-mode harmonic approximation, has not been affirmed numerically. Instead, the hexagonal droplets coexist with the homogeneous phase. As pointed out by Ortix \textit{et~al.}~\cite{ortix2018, ortix2008-1, lorenzana2001, lorenzana2002}, the bottom region of the $\phi_{0}$-$a_{2}$ phase diagram in Fig.~\ref{nmode} is characterized by sharp interfaces, which cannot be reproduced by a low $N$-mode approximation. Therefore, it should be modeled using the uniform density approximation. In Fig.~\ref{nmode}, this corresponds to the region $0.012\gtrsim a_2 \gtrsim 0.006$.

\section{\label{conclusions}Conclusions}

We have constructed the equilibrium phase diagram of a planar two-fluid phase-field model, combining Cahn-Hilliard phase separation with screened electrostatics. The stability regions of pure regular modulated phases, as well as their coexistence, agree qualitatively with results obtained for other SALR systems, in particular dipole-dipole models of insoluble Langmuir monolayers. Homogeneously mixed and macroscopically separated phases are observed, as well as a microphase of hexagonally-ordered droplets and lamellar stripes. The lamellar phase is central to the diagram, as it is invariant to the interchange of the two components that make up the homogeneous phase. The hexagonal-droplet phase surrounds it, because it is a periodic solution allowing for unequal concentrations of the constituents. Such hexagonal arrangements of cylinders are also found in three dimensions, where they are complemented by a body-centered cubic arrangement of spheres, a bicontinuous gyroid phase~\cite{castelletto2004, hamley1995, vassiliev2006, floudas2026, vigil2023} and long-lived metastable perforated lamellar phase~\cite{andelman-rev}.

The primary results are obtained within the two-mode harmonic approximation, while higher orders are examined to verify their robustness. Comparison with the numerical results demonstrates the predictive value of the analytical approach presented here. The two methods complement each other, as the analytical approximation allows for systematic free-energy comparison among the prescribed morphologies. Numerical simulations, on the other hand, can reveal more complex structures, including disordered labyrinthine shapes and amorphous droplet configurations~\cite{grant2027}. Assessing the relative thermodynamic stability of such complex phases, however, requires further investigation, exceeding the scope of the present two-mode harmonic approximation study.

Several opportunities for future research emerge from these results. The homogeneous/hexagonal-droplet coexistence regions identified here provide a useful starting point for numerical simulations of related phenomena in the Cahn-Hilliard with screened electrostatics model. The qualitative similarities between SALR phase diagrams motivate a more systematic inquiry into their dependence on the particular form of the competing interactions. Extending the analysis to three dimensional systems would provide access to additional morphologies that can enrich the phase diagram. In addition, real-life two-dimensional systems interact via a genuine three-dimensional potential, which can in principle yield quantitatively different equilibrium phase diagrams~\cite{coto2019}. Another interesting direction is droplet growth and division~\cite{weirich2019}, as explored in the context of chemically active phase separation~\cite{zwicker2017}. That is, connecting reaction-mediated effective long-range repulsion like that considered here and spontaneous droplet division.

\section*{\label{acknowledgements}Acknowledgments}

E. Posp{\'i}\v{s}ilov{\'a} acknowledges support from the National Scholarship Programme of the Slovak Republic for the Support of Mobility of Students, PhD Students, University Teachers, Researchers and Artists. The programme is funded by the Ministry of Education, Research, Development and Youth of the Slovak Republic. Numerical optimizations were performed using the computational resources procured in the national project National competence centre for high performance computing (project code: 311070AKF2) funded by European Regional Development Fund, EU Structural Funds Informatization of society, Operational Program Integrated Infrastructure.

\bibliography{bibliography}

\appendix
\section{\label{nmode-app}\boldmath{$N$}-mode Approximation for the Dipole-Dipole Model}

While the Expressions \eqref{f_ifc_L}, \eqref{f_ifc_D} for $f^{\mathrm{ifc}}$ remain valid also for the dipole-dipole model by Andelman \textit{et~al.}~\cite{andelman1987}, the free-energy density of the electrostatic field generated by the repulsive dipole-dipole interaction, corresponding to the free-energy density given by Eq.~\eqref{fun-dd}, in the general $N$-mode harmonic approximation reads
\begin{subequations}
\begin{align}
f^{\mathrm{ele}}_{L} = -\frac{1}{4}\,b\sum_{n=1}^{N}A_{n}^{2}(nk) \, , \label{f_ele_dd_L}\\
f^{\mathrm{ele}}_{D} = -\frac{3}{4}\,b\sum_{n=1}^{N}A_{n}^{2}(nk) \, , \label{f_ele_dd_D}
\end{align}
\end{subequations}
and the double-well part of the free-energy density, corresponding to the choice of the double well according to Eq.~\eqref{fun-dd}~\cite{andelman1987}, for the lamellar and hexagonal-droplet pattern in the two-mode approximation ($A_{1} = A$, $A_{2} = B$) is equal to
\begin{subequations}
\begin{align}
f^{\mathrm{dw}}_{L} &= \frac{\phi_{0}^{2}}{2}\left(\frac{\phi_{0}^{2}}{2} + \alpha\right) - \frac{1}{4}\,\Gamma_{\mathrm{A}}\left(A^{2} + B^{2}\right) + \notag\\
&\quad + \frac{3}{32}\left(A^{4} + B^{4}\right) + \frac{3}{8}\,A^{2}B\left(B + 2\phi_{0}\right) \, , \label{f_dw_dd_L} \\
f^{\mathrm{dw}}_{D} &= \frac{\phi_{0}^{2}}{2}\left(\frac{\phi_{0}^{2}}{2} + \alpha\right) - \frac{3}{4}\,\Gamma_{\mathrm{A}}\left(A^{2} + B^{2}\right) + \notag\\
&\quad + \frac{45}{32}\left(A^{4} + B^{4}\right) + \frac{3}{2}\,\phi_{0}\left(A^{3} + B^{3}\right) + \notag \\
&\qquad + \frac{9}{4}\,A^{2}B\left(2B + \phi_{0}\right) + \frac{9}{4}\,A^{3}B \, , \label{f_dw_dd_D}
\end{align}
\end{subequations}
where $\Gamma_{\mathrm{A}} = -\alpha - 3\phi_{0}^{2}$ is again a substitute for the mean concentration $\phi_{0}$.

The dispersion relation for the DD model is
\begin{equation}
\sigma(k) = -k^{2}\left[-\Gamma_{\mathrm{A}} + k^{2} - k\right],
\label{sigma-dd}
\end{equation}
where $\Gamma_{\mathrm{A}} = -A - 3\phi_{0}^{2}$. This dispersion relation implies
\begin{equation}
A = \frac{1}{4} - 3\phi_{0}^{2} \, ,
\label{mixing-dd}
\end{equation}
for the LSA line. The homogeneous solution with $\phi = \phi_{0}$ is stable for values of $A$ above this LSA line.

\end{document}